# Moore Families in Database Repair Semantics

[1]Madjid Eshaghi Gordji,[2]Mohammad bagha,[3]Mohammad Ali Berahman

Corresponding author Email: meshaghi@semnan.ac.ir
[1,2,3]Department Of Mathematics, Semnan University, Semnan, Iran

**Abstract**

Database repairs are commonly understood as admissible states obtained from an inconsistent instance by enforcing a given collection of integrity constraints. In many settings, the family of all repairs carries a rich closure structure. This paper studies repair semantics through the lens of Moore families, that is, families of sets closed under arbitrary intersections. We show that this viewpoint clarifies the algebraic organization of repairs, supports a natural notion of closure-generated semantics, and provides a framework for analysing ambiguity through star constraints. In particular, we identify the 2-star condition as a structural criterion governing the existence of a common upper repair above any two admissible repairs. This yields a simple order-theoretic explanation of when local branching in repair space can or cannot be merged.

## Introduction

The notion of repair has become central in the study of inconsistent databases. Given a database instance that violates some prescribed integrity constraints, one typically seeks alternative instances that satisfy the constraints while remaining as close as possible to the original data. Different repair semantics vary according to the underlying distance measure, preference relation, or update policy, but they all produce a family of admissible states that can be studied as a mathematical object in its own right. A useful perspective emerges when the collection of admissible states is closed under arbitrary intersections. Such families are known as Moore families and are familiar from closure systems, formal concept analysis, and lattice theory. Once repairs form a Moore family, one may reason about them using closure operators, inclusion order, and the interaction between lower approximations and maximal compatible extensions. This viewpoint is particularly natural when one is interested not only in individual repairs but also in the geometry of the repair space: how repairs overlap, whether they can be jointly extended, and when ambiguity persists between several locally admissible choices. To address this point, we introduce {star constraints} on Moore families. Our discussion of these constraints is confined to the intersection-closed setting; without the Moore-family assumption, their mutual relationships may fail. Informally, these constraints regulate how admissible sets may overlap around a common core while remaining pairwise distinct. The case $k=2$ is the most immediate one for repair semantics, because it speaks directly to whether two admissible branches can be merged. The aim of this paper is therefore twofold. First, we show how database repair semantics can be described abstractly in terms of Moore families and the closure operators they induce. Second, we explain how additional star constraints capture a form of bounded ambiguity in the resulting repair structure. The presentation is intentionally structural: rather than committing to a specific repair algorithm, we isolate the closure-theoretic conditions under which the family of repairs admits a transparent order-theoretic analysis.

We begin by recalling the basic notion of a Moore family.

Definition1

Let X be a set. A family $U_{fam} \subseteq \mathcal{P}(X)$ is called a {Moore family} if it is closed under arbitrary intersections, that is, for every subfamily $\{U_i : i \in I\} \subseteq U_{fam}$, $\bigcap_{i \in I} U_i \in U_{fam}$.

Moore families are precisely the systems of closed sets of closure operators. If $U_{fam}$ is a Moore family on X, one may define a closure map $c: \mathcal{P}(X) \to \mathcal{P}(X)$ by $c(A) = \bigcap\{U \in U_{fam} : A \subseteq U\}$, whenever the set on the right is nonempty. In standard situations one assumes $X \in U_{fam}$, so that c(A) is always defined. The operator c is extensive, monotone, and idempotent, and $U_{fam}$ is exactly the family of fixed points of c. In the context of database repair, the ambient set X may be viewed as the universe of all atomic facts under consideration, while $U_{fam}$ represents the family of admissible or repaired states. The closure condition means that any common information shared by a collection of repairs is itself admissible. This is often natural when admissibility is expressed negatively, for example by forbidding certain combinations of facts.

The Moore-family assumption is not automatic in every repair formalism. Some semantics are based on maximality or preference principles that are not stable under intersection. The present framework therefore applies to those repair settings in which admissibility behaves like a closure system, or can be represented by one.

## Closure-generated repair semantics

Suppose now that a repair semantics is given by a Moore family $U_{fam} \subseteq \mathcal{P}(X)$.

Then each subset $A \subseteq X$ determines a canonical admissible enlargement, namely the least admissible set containing A, when such a set exists.

In closure-theoretic terms, this is simply $c(A)$. This suggests a general methodology: instead of defining repairs directly as selected models of a constraint set, one may begin with a closure operator whose fixed points encode admissible states.

The repaired form of a tentative update or partial instance A is then the closure c(A). When several closed supersets are possible and no least one exists under the intended preference relation, the family structure itself becomes the object of study.

The order-theoretic picture is straightforward. Since $U_{fam}$ is closed under intersections, the poset $\left(U_{fam}, \subseteq\right)$ is a complete meet-semilattice. Infima are given by intersections, and whenever joins exist inside $U_{fam}$, they represent least common admissible extensions. Thus the possibility of combining two repairs into a common stronger repair is not automatic: it depends on whether their union can be extended to a least admissible upper bound, and in particular on whether the union itself is admissible.

From the standpoint of inconsistency management, this observation separates two phenomena: {local compatibility}, meaning that two repairs share a common admissible core; {global mergeability}, meaning that they can be combined into a single admissible state above both. The first is guaranteed in a Moore family by intersection closure. The second is more delicate, and this motivates the star conditions introduced below.

## Star constraints and repair ambiguity

We now formulate a family of structural constraints that control how admissible sets may intersect.

Definition2

Let $U_{fam}$ be a Moore family. For an integer $k \geq 2$, we say that $U_{fam}$ is {k-star} if for every choice of pairwise distinct sets $A_1, \ldots, A_k, A \in U_{fam}$ such that $A = \bigcap_{i=1}^{k} A_i$, there exist distinct indices $i, j \in \{1, \ldots, k\}$ such that $A_i \cup A_j \in U_{fam}$.

Intuitively, the k-star condition says that if several admissible states meet in a common admissible core, then at least two of them are already jointly extendable by simple union. In repair language, this rules out certain configurations of persistent branching above a shared fragment. The case k=2 is especially transparent.

Definition3

A Moore family $U_{fam}$ is called {2-star} if for every pair of distinct sets

$$A_1, A_2 \in U_{fam}, A_1 \cup A_2 \in U_{fam}.$$

Since $A_1 \cap A_2 \in U_{fam}$ holds automatically in every Moore family, the above formulation is equivalent to the $k=2$ instance of the previous definition. In other words, a Moore family is 2-star exactly when every pair of admissible sets has admissible union.

Although this makes the 2-star case algebraically simple, the star terminology remains useful because it emphasizes the intended interpretation in terms of overlap, branching, and possible generalization to higher-arity conditions.

The Moore family assumption is essential in this section. Without closure under arbitrary intersections, the behavior of star properties may change substantially, and implications between different star conditions need not hold.

For example, let $\mathcal{U} = \{ \{1\}, \{2\}, \{1,2\}$ Then $\mathcal{U}$ is not a Moore family, since $\{1\} \cap \{2\} = \emptyset \notin \mathcal{U}$ Thus, outside the Moore-family setting, star properties should be regarded as independent unless further structural assumptions are imposed.

The significance of the 2-star property for repair semantics is immediate: any two admissible repairs can be merged simply by taking their union, and that union remains admissible. Hence pairwise ambiguity is always resolvable at the level of admissible states.

When the property fails, there exist two repairs that cannot be jointly realized without leaving the admissible region. More generally, higher star conditions constrain the combinatorics of branching around a common intersection.

They do not force complete distributive behaviour, but they exclude certain irreducible patterns of incompatibility. In this sense, star properties measure the extent to which local admissible alternatives admit partial recombination.

## Order-theoretic interpretation

Because a Moore family is ordered by inclusion, one may reinterpret the preceding definitions in lattice-theoretic language. The meet of any family of admissible states is their intersection. The existence of joins, however, is conditional. If $U_{fam}$ is 2-star, then every pair has union in $U_{fam}$, and this union is automatically their least upper bound in $(U_{fam}, \subseteq)$Thus a 2-star Moore family is in fact a lattice with binary joins given by unions. This observation yields a useful structural principle.

Let $U_{fam}$ be a Moore family. Then the following are equivalent: $U_{fam}$ is 2-star; for all A,B$\in U_{fam}$, the union $A \cup B$ belongs to $U_{fam}$; $(U_{fam}, \subseteq)$is closed under binary joins, and those joins are given by unions.

Proof

The equivalence of (i) and (ii) is exactly the content of the definition of 2-star for Moore families. If (ii) holds, then for any $A, B \in U_{fam}$, the set $A \cup B$ is an upper bound of A and B in $U_{fam}$, and any other upper bound $C \in U_{fam}$ must contain $A \cup B$. Hence $A \cup B$ is the least upper bound, proving (iii). Conversely, if binary joins exist and are given by unions, then unions of pairs of members of $U_{fam}$ belong to $U_{fam}$, so (ii) follows.

From the viewpoint of repairs, this means that 2-star semantics support canonical pairwise amalgamation. Two admissible repaired states do not merely coexist; they possess a least common admissible extension. This is a strong form of coherence, and in many applications it sharply reduces the effective ambiguity of the repair space.

## Examples and non-examples

Let X be any set and let $U_{fam} = \mathcal{P}(X)$. Then $U_{fam}$is a Moore family and is trivially 2-star, indeed k-star for every $k \geq 2$, since all unions and intersections belong to $U_{fam}$. Let $X = \{1,2,3\}$ and $U_{fam} = \{\emptyset, \{1\}, \{2\}, \{1,2\}\}$.This is a Moore family. It is also 2-star, since the union of any two members again lies in $U_{fam}$.

Let $U_{fam} = \{\emptyset, \{1\}, \{2\}, \{1,2\}\}$.Then $U_{fam}$ is a Moore family, because intersections of members remain in $U_{fam}$. However, it is not 2-star, since $\{1\} \cup \{2\} = \{1,2\} \notin U_{fam}$.In this example the admissible states branch above the common core $\emptyset$, but no pairwise merger is available.

These examples show that intersection closure alone does not guarantee any nontrivial union behaviour. The star conditions therefore represent genuine additional assumptions on the repair structure.

## Consequences for repair theory

The Moore-family perspective suggests a way of organizing repair semantics independently of implementation details. Instead of asking only which states count as repairs, one also studies the closure pattern of the whole repair family. Several consequences follow.

First, if repairs form a Moore family, then every collection of repairs has a greatest common admissible fragment, namely its intersection. This provides a canonical notion of consensus information shared by all repairs under consideration.

Second, if the family is moreover 2-star, then every two repairs admit a least common admissible extension. Thus local incompatibility is limited: any two repaired states can be fused without leaving the repair space.

Third, when higher star conditions are imposed, one obtains restrictions on multi-branch ambiguity. These conditions do not eliminate multiplicity of repairs, but they force some degree of recombination among repairs sharing a common core.

This may be useful in settings where one wishes to control fragmentation of admissible solutions. Accordingly, star constraints can be read as structural design principles for repair semantics. If a semantics is too permissive, admissible states may fragment into many isolated branches. If it satisfies suitable star conditions, the repair space becomes more navigable and more amenable to algebraic analysis.

## Conclusion

This paper has proposed a closure-theoretic approach to database repair semantics based on Moore families. When admissible states are closed under arbitrary intersections, they form a natural environment for defining closure operators, studying common information, and analysing the order structure of repairs. Within this setting, star constraints provide a concise language for expressing when distinct admissible branches can be partially recombined. The 2-star condition is especially significant: it is exactly the requirement that any two admissible repairs have admissible union, equivalently that binary joins exist and are given by unions. This gives a simple structural characterization of pairwise mergeability in repair spaces. Several directions remain open. First, one may ask which standard repair semantics from the database literature induce Moore families, and under what reformulations. Second, not every repair formalism induces a Moore family. The framework therefore applies only to systems whose admissible states are intersection-closed, or can be recast in that form. In particular, the explanatory role of star constraints developed here depends essentially on that closure-theoretic assumption. Third, higher star conditions deserve further study, especially in connection with branching complexity and canonical amalgamation of families of repairs. More broadly, the main message is that repair semantics can be studied not only algorithmically or model-theoretically, but also algebraically. Moore families offer a simple and robust language for doing so.